\documentclass[prl, twocolumn, superscriptaddress]{revtex4-2}
\usepackage{graphicx}
\usepackage{dcolumn}
\usepackage{bm}
\usepackage{graphicx}
\usepackage{color,soul}
\usepackage{amsmath,amssymb}
\usepackage{mathrsfs}
\usepackage{color}
\usepackage{afterpage}
\usepackage{pifont}
\usepackage{xcolor}
\usepackage{physics}
\usepackage[version=3]{mhchem}
\usepackage{natbib}
\usepackage[colorlinks=true, citecolor=blue, linkcolor=blue, urlcolor=blue]{hyperref}
\usepackage{soul}
\usepackage[caption=false]{subfig}
\usepackage{xtab,afterpage}
\usepackage{lipsum}
\usepackage{array}
\usepackage{multirow}

\begin{document}

\preprint{APS/123-QED}

\title{Ultrafast Light-Induced Multipole Currents}

\author{Sajjan Sheoran}
\email{sajjans@tcd.ie}
\affiliation{School of Physics and CRANN Institute, Trinity College Dublin,
Dublin 2, Ireland}

\author{Pratibha Dev}
\email{pdev@lps.umd.edu}
\affiliation{Laboratory for Physical Sciences, College Park,
Maryland 20740, USA}

\author{Stefano Sanvito}
\email{sanvitos@tcd.ie}
\affiliation{School of Physics and CRANN Institute, Trinity College Dublin,
Dublin 2, Ireland}

\date{\today}

\begin{abstract}
Electric and magnetic multipoles have recently emerged as useful order parameters in quantum materials. We demonstrate that ultrafast optical excitation can generate multipole currents and that their dependence on the polarization direction of a linearly polarized pulse provides a fingerprint of the symmetry class of transported multipoles. Using time-dependent tight-binding simulations and symmetry analysis for altermagnetic 
Lieb lattices and nonmagnetic transition-metal dichalcogenides, we predict sizable ultrafast Hall-like electric quadrupole (EQ) and magnetic octupole currents. In the transition-metal dichalcogenide model, we identify \textit{pure} ultrafast electric-quadrupole transport, whose direction reverses with multicycle circularly polarized pulse helicity. The residual response is determined by the photoexcited density matrix and momentum-space multipole textures without requiring equilibrium local or global multipole order. The physics outlined here provides a route towards \textit{ultrafast multipoletronics} 
originating from the materials' charge and spin anisotropies.
\end{abstract}

\maketitle
\textit{Introduction.}
Charge and magnetic multipoles, quantifying aspherical charge and spin distributions, provide a powerful framework for describing complex electronic order in condensed 
matter~\cite{Stevens1952, Kusunose2008, Suzuki2017, Watanabe2018, Santini2009}. For example, spontaneous multipolar ordering has been extensively explored in strongly correlated materials to understand various emergent phenomena, including the multipolar Kondo effect~\cite{Cox1987, Sakai2011,Fu2020}  and unconventional superconductivity~\cite{Tsujimoto2014,Patri2022, Sakai2025}. The emergence of unconventional magnetism has put forward multipoles as relevant order parameters to classify different 
equilibrium phases~\cite{hayami2020bottom, vsmejkal2022beyond, yuan2021prediction, bhowal2024ferroically, gonzalez2021efficient, mazin2021prediction, winkler2025gauge, sheoran2026negative, sheoran2025spontaneous}, where the ferroic ordering of magnetic multipoles accounts for the breaking of time-reversal symmetry in altermagnets 
(AMs) despite the absence of net magnetization ~\cite{bhowal2024ferroically, verbeek2024nonrelativistic, tani2025multipole, hayami2020bottom, winkler2025gauge}.  

In analogy with spin~\cite{Dyakonov1971, Hirsch1999, Rashba2003, Sinova2004, gnoatto2026controlling} and 
orbital currents~\cite{Bernevig2005, go2018intrinsic}, recent linear-response theories for multipole transport 
show that higher-rank electric and magnetic multipoles can also be transported. This gives rise to unconventional 
multipole Hall effects, such as electric quadrupole (EQ) and magnetic octupoles (MO), $\mathbf{M}_{ij}$, in 
AMs and even non-magnets~\cite{lxkx-ypbg, 5hqs-v6y4, ko2025magnetic}. Hence, multipoles not only provide 
a way to describe materials properties, but also offer a tool to control the magnetic and electronic order. For 
example, MO currents exert torques and may drive N\'{e}el-vector ($\mathbf{N}$) switching in 
AMs~\cite{lxkx-ypbg, kang2025octupole, han2026deterministic}, through the $\mathbf{N}\cdot\mathbf{M}_{ij}$ coupling 
term in the Landau free energy expansion~\cite{PhysRevLett.132.176702}. 
Notwithstanding this progress, multipole physics of AMs is still in its infancy. For example, experimental demonstrations of multipolar transport remain limited~\cite{kang2025octupole, lee2026observation}, and theoretical studies primarily focused on steady-state responses~\cite{lxkx-ypbg, ko2025magnetic}.

Ultrafast laser pulses are a well-established means for generating charge, spin, and orbital  currents~\cite{Kampfrath2013,Hurst2018,Busch2023Spin,Busch2023OAM}, in magnetic and non-magnetic materials, both metals and insulators. The material's response can be further  controlled through the pulse polarization, carrier-envelope phase, and duration, characterized by its  full width at half maximum (FWHM)~\cite{Schiffrin2013,Higuchi2017,Kampfrath2013,Qiu2021,Hanus2023}. These advances motivate extending ultrafast optical generation and control to higher-rank multipole currents without charge and orbital currents, whose predicted magnitudes can be comparable to those 
of charge and spin currents~\cite{5hqs-v6y4}.

In this Letter, we investigate femtosecond laser-driven residual EQ and MO currents in an altermagnetic Lieb-lattice model and a non-magnetic transition-metal dichalcogenide (TMD) model. We establish how their polarization-angle dependence reflects the symmetry of the transported multipole. Circularly polarized multicycle pulses produce a distinct regime in the TMD, where EQ currents remain finite, while charge and orbital currents are suppressed. Reversing the helicity reverses the EQ currents, providing optical control over multipole transport. These results demonstrate optical control of multipole transport without requiring either a local or global equilibrium order of the transported multipoles.

\begin{figure}
\centering
\includegraphics[width=0.95\linewidth]{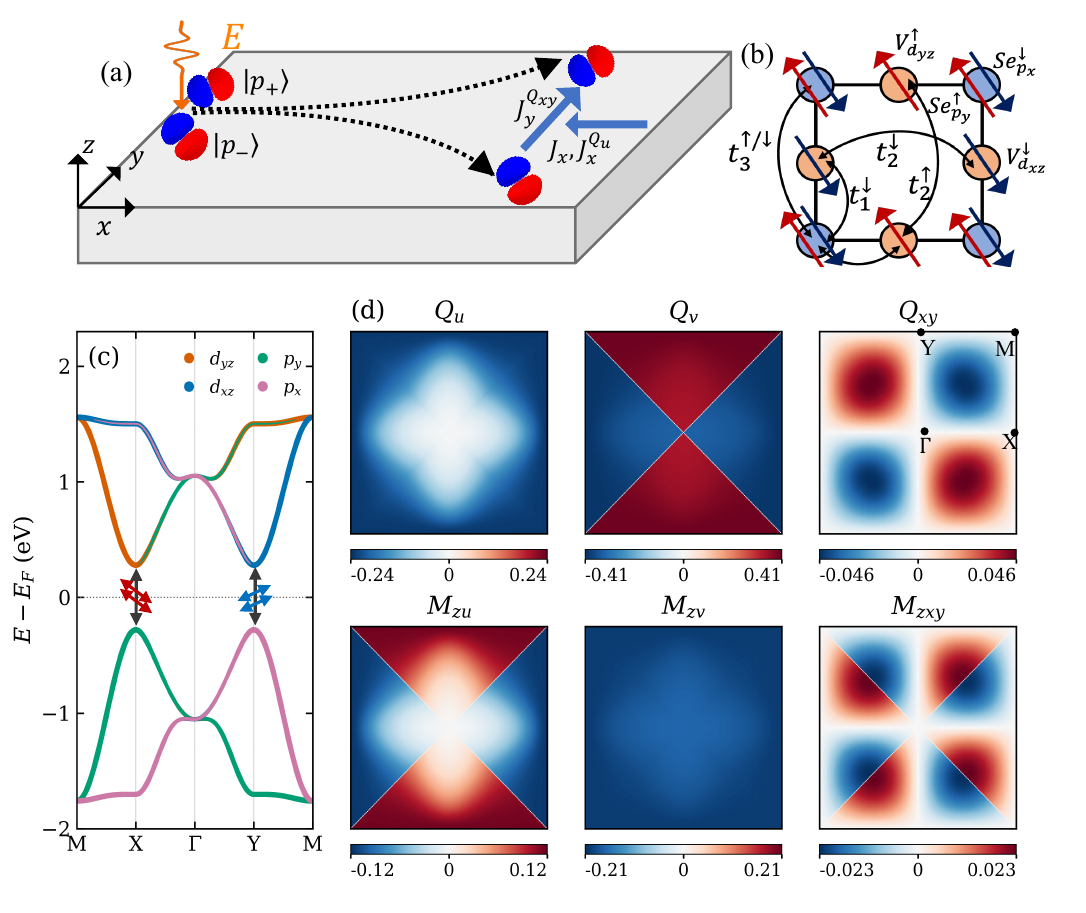}
\caption{(a) Schematic illustration of ultrafast light-induced electric multipole currents. An ultrafast pulse 
polarized along the $x$-direction drives anisotropic orbital motion involving the 
\((|p_x\rangle \pm |p_y\rangle)/\sqrt{2} \equiv \ket{p_{\pm}}\) orbitals, generating longitudinal charge \(J_x\) and \(J_x^{Q_u}\) 
currents, as well as a transverse \(J_y^{Q_{xy}}\). (b) Schematic representation of dominant hopping for 
low-energy LLM. (c) Orbital-projected band structure for AM LLM. (d) EQ and MO textures for the VB in 
the full 2D Brillouin zone.}
    \label{fig:1}
\end{figure}

\textit{Electric and magnetic multipoles ---} 
The EQ moment is described by the traceless rank-2 tensor
\({\mathcal{Q}}_{ij}
=
\int d^3r\,
\rho(\mathbf r)
\left(
r_i r_j-\frac{1}{3}r^2\delta_{ij}
\right),\)
where $\rho(\mathbf r)$ is the electronic charge density and $i,j\in\{x,y,z\}$. To resolve the contributions from the 
different EQ components within a local atomic-orbital subspace, we adopt the dimensionless rank-2 operators 
constructed from the dimensionless atomic orbital-angular-momentum (OAM) operators, 
\(Q_{3z^2-r^2}=\frac{c_l}{\sqrt{3}}
\left(2L_z^2-L_x^2-L_y^2\right)\),
\(Q_{x^2-y^2}=c_l
\left(L_x^2-L_y^2\right)\), 
and
\(Q_{ij}=c_l\{L_i,L_j\}\)
\((i,j=x,y,z;\; i\neq j)\) 
[see Sec. S1 of Supplemental Material (SM)~\cite{SuMa}]. Here, $c_l= \frac{-2}{(2l-1)(2l+3)}$ 
with $c_p=-2/5$ and $c_d=-2/21$~\cite{Kusunose2008,hayami2018classification, hayami2018microscopic, kusunose2020complete}. 
For example, the charge density of the ($\ket{p_x} \pm \ket{p_y})/\sqrt{2}$ orbitals gives rise to same
electric monopole and two nonzero EQ components \(\langle Q_u\rangle=\frac{-2}{5\sqrt{3}} \) and
\(\langle Q_{xy}\rangle=\frac{2}{5} (-\frac{2}{5})\) ($u$ and $v$ are the shorthand notations for $3z^2-r^2$ 
and $x^2-y^2$, respectively). Therefore, a pure electric $Q_{xy}$ current will arise, if the  $(\ket{p_x}+\ket{p_y})/\sqrt{2}$ 
and $(\ket{p_x}-\ket{p_y})/\sqrt{2}$ orbitals carry equal charge currents in opposite directions, and a mixed 
charge and EQ $Q_u$ current, if they move along the same direction [see schematics in Fig.~\ref{fig:1}(a)].  

The MO density is then described by MO operators constructed as \(M_{qij}\equiv S_q Q_{ij}\), where \(S_q\) is 
the spin operator~\cite{lxkx-ypbg}. Note that we use the dimensionless forms of the OAM and spin operators. 
The resulting currents are reported in a charge-equivalent normalization, allowing their magnitudes to be 
compared~\cite{lxkx-ypbg, 5hqs-v6y4, ko2025magnetic}. MO $M_{xij}$ and $M_{yij}$ moments are always forbidden 
by spin-only symmetry operations in the non-relativistic collinear limit~\cite{vsmejkal2022beyond,159t-fq4k, SuMa}.

\textit{Lieb Lattice Model ---} Lieb-lattice compounds, including V\(_2\)Se\(_2\)O, RbV$_2$Te$_2$O, 
KV\(_2\)Se\(_2\)O, and La\(_2\)O\(_3\)Mn\(_2\)Se\(_2\)~\cite{ma2021multifunctional, jiang2025metallic, zhang2025crystal, tan2025crystal, kaushal2025altermagnetism, sheoran2026negative, wei20252},
have been theoretically proposed as possible hosts for \(d\)-wave altermagnetism. 
We consider a two-dimensional tight-binding Lieb-lattice model (LLM), inspired by V$_2$Se$_2$O, 
featuring direct-gap valleys at the X and Y points (see SM Sec. S2~\cite{SuMa}). The valleys exhibit 
spin-orbital-valley locking, namely the X valley is composed primarily of Se-$p_y^\uparrow$ valence and 
V-$d_{yz}^\uparrow$ conduction states, whereas the Y valley is formed by Se-$p_x^\downarrow$ valence 
and V-$d_{xz}^\downarrow$ conduction states [Fig. 1(c)]. Consequently, the low-energy bands are well 
captured by an eight-band tight-binding Hamiltonian (SM Sec. S2.1~\cite{SuMa}). The dominant hopping 
interactions governing the low-energy valence band (VB) and conduction band (CB) of the LLM are illustrated 
in Fig.~\ref{fig:1}(b), and the corresponding band structure is shown in Fig.~\ref{fig:1}(c).

\textit{Multipole Analysis of the LLM ---} The nontrivial spin point group (SPG) of the LLM is \({}^{-1}4{}^{1}m{}^{-1}m\), 
with superscripts denoting the corresponding operations in the decoupled spin space~\cite{vsmejkal2022beyond}. 
The calculated momentum-space multipole texture, $\langle\psi_{nk}|O|\psi_{nk}\rangle$, is shown in Fig.~\ref{fig:1}(d). 
Under \(^{-1}C_{4z}\) symmetry, $\langle Q_u\rangle_{n,C_{4z}\mathbf{k}} =\langle Q_u\rangle_{n,\mathbf{k}}$ and 
$\langle Q_v\rangle_{n,C_{4z}\mathbf{k}} =-\langle Q_v\rangle_{n,\mathbf{k}}$. Thus, \(Q_u\) and \(Q_v\) exhibit 
ferroic and antiferroic EQ textures, respectively [Fig.~\ref{fig:1}(d)]. Similarly, the MO \(M_{zu}\) and \(M_{zv}\) 
exhibit antiferroic and ferroic ordering, respectively. The ferroic nature of \(Q_u\) and \(M_{zv}\) allows nonzero 
local and global moments [Table~\ref{tab:spg_multipoles_compact}]. The finite global $M_{zv}$ moment characterizes 
the same magnetic symmetry as the nonrelativistic $d_{x^2-y^2}$-wave spin splitting. By contrast, \(Q_v\), \(M_{zu}\) 
are locally active, as they transform as a totally symmetric representation of the local symmetry group $^{1}m^1m^{1}2$ 
of the V sites. Thus, $Q_v$ and \(M_{zu}\) are staggered between the two V sites and are considered ``\textit{hidden}'', 
as they are non-zero locally but vanish globally. Among the EQ and MO, only $Q_u$, $Q_v$, $M_{zu}$, and $M_{zv}$ 
are symmetry-allowed as local or global equilibrium moments in the LLM.

However, $Q_{xy}$ and $M_{zxy}$ still form finite momentum-space textures as they can be nonzero at generic 
\(\mathbf{k}\)-points, but vanish along symmetry-invariant lines or at high-symmetry points, where the corresponding 
multipole is odd under an operation of the little group [Fig.~\ref{fig:1}(d)]. These textures support photoinduced $Q_{xy}$ and 
$M_{zxy}$ currents despite the absence of corresponding local or global equilibrium moments. The $Q_{xz}$, $Q_{yz}$, 
$M_{zxz}$, and $M_{zyz}$ textures vanish throughout the 2D Brillouin zone, owing to the combined constraints of 
$^1C_{2z}$ and the spin-only anti-unitary symmetry $C_{2\perp}\mathcal T$, where $C_{2\perp}$ is a two-fold rotation 
around an axis perpendicular to the collinear spin axis and $\mathcal T$ is the time-reversal operation (see SM Sec. S3~\cite{SuMa}). 

\begin{figure}
    \centering
    \includegraphics[width=0.9\linewidth]{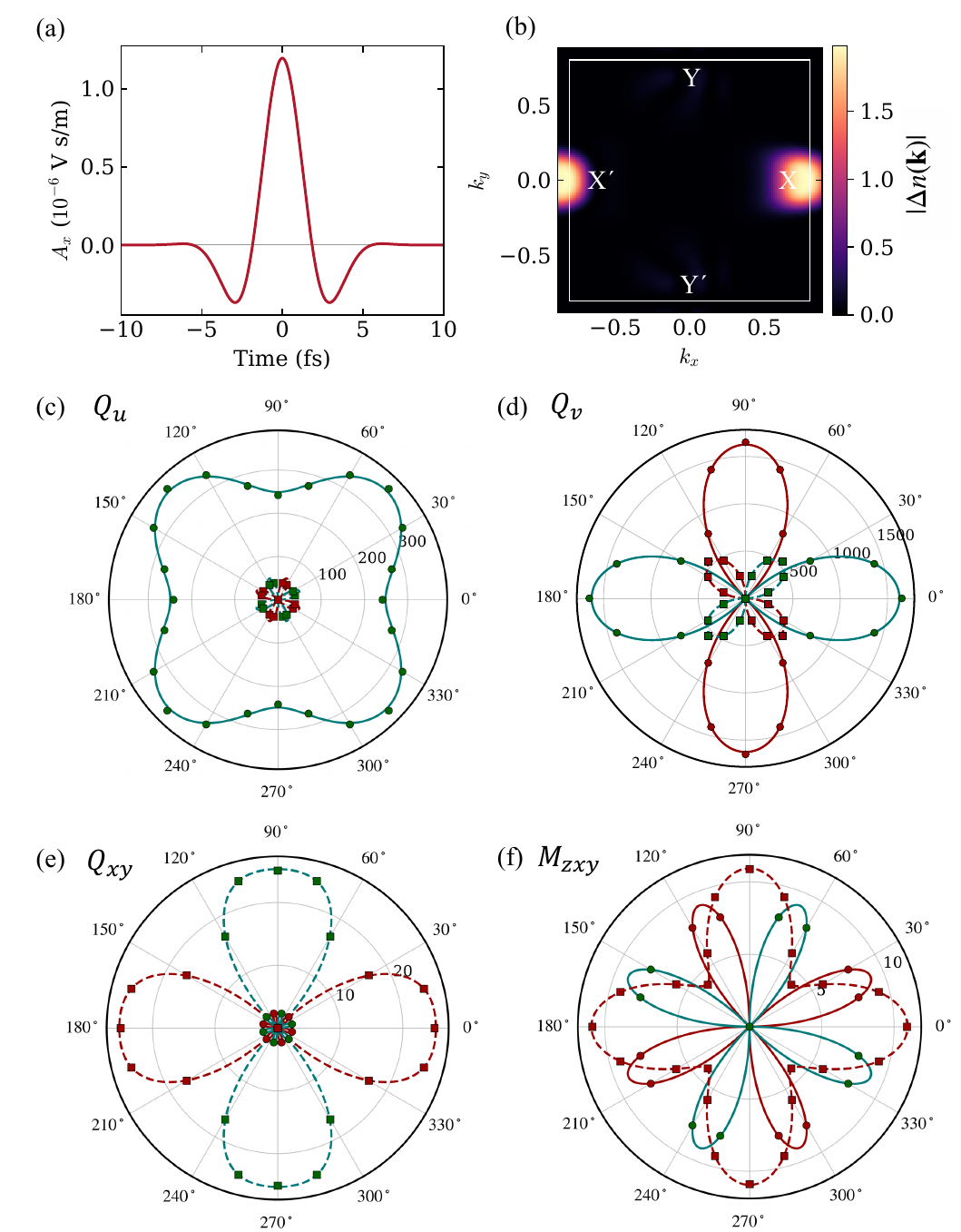}
\caption{
(a) Valley-gap-tuned ultrafast pulse polarized along the \(x\) direction and (b) the corresponding excitation 
profile in the \(k_x\)-\(k_y\) plane ($k_x$ and $k_y$ are in $\AA^{-1}$). The post-pulse residual multipole currents 
are plotted as a function of the linear-polarization direction in the \(x\)-\(y\) plane. (c) longitudinal (solid) and 
transverse (dashed) components \(J_{\parallel}^{Q_u}\) and \(J_{\perp}^{Q_u}\), where \(J_\parallel^O=\mathbf n\cdot\mathbf J^O\) and \(J_\perp^O=(\hat{\mathbf z}\times\mathbf n)\cdot\mathbf J^O \).  The units of currents are in $A/m$. The red and green curves denote the positive and negative values, respectively. Dots and squares are numerical results, while solid and dashed curves are fits using Eq.~(3). (d), (e), and (f) 
plot $Q_v$, $Q_{xy}$, and $M_{zxy}$-resolved currents respectively.}
\label{fig:2}
\end{figure}

\textit{Multipole currents in LLM ---}  
To probe ultrafast currents, we first apply a valley-gap-resonant sinusoidal single-cycle pulse with a Gaussian 
envelope having photon energy \(0.56\) eV, FWHM $5.0$ fs, and fluence 0.60 mJ/cm$^2$ [Fig.~\ref{fig:2}(a)]. 
We use the quantum Liouville equation to describe the ultrafast electron dynamics (SM Sec. S1~\cite{SuMa}). 
In the 2D LLM, an \(x\)-polarized single-cycle pulse produces an anisotropic excitation around \(X\) [Fig.~\ref{fig:2}(b)], 
where the valley-selective linear dichroism is governed by the optical selection rules of the $C_{2v}$ little group. 
For light polarized along $x$, a nonzero optical matrix element $\langle\psi_c|v_x|\psi_v\rangle$ requires 
\( A_2\otimes B_1\otimes B_2 \supset A_1, \) where $A_2$ and $B_2$ denote the irreducible representations (irreps) 
of the CB and VB, respectively, $B_1$ is the irrep of the $v_x$, and $A_1$ is the totally symmetric 
irrep~\cite{dresselhaus2007group}. Similarly, \(y\)-polarized light selectively excites near the \(Y\) valley. 

We then examine the charge, spin, EQ and MO currents as functions of the in-plane linear-polarization direction 
$\mathbf{n}$. For an operator $O$, the charge-equivalent current density is calculated as
\begin{equation}
J_\alpha^{O}(t)
=
\frac{e}{A_{\mathrm{cell}}N_k}
\sum_{\mathbf{k}}
\mathrm{Tr}\!\left[
\rho_{\mathbf{k}}(t)\,
\frac{1}{2}
\left\{v_\alpha(\mathbf{k},t),O\right\}
\right],
\end{equation} 
where $e$ is the electronic charge, $N_k$ is the number of sampled $\mathbf k$ points, $A_{\mathrm{cell}}$ is the in-plane unit-cell area, $\alpha=x,y$,
and $\{ , \}$ is the anti-commutator. 
Residual currents are evaluated after the pulse using the energy-diagonal part of the density matrix 
(Sec.~S1 of the SM~\cite{SuMa}). The polarization-dependent photoexcitations near the $X$ and $Y$ 
valleys, together with the velocity--multipole matrix elements, determine the resulting currents. 
Figures~\ref{fig:2}(c) through \ref{fig:2}(f) show the post-pulse residual currents for $Q_u$, $Q_v$, $Q_{xy}$ 
and $M_{zxy}$, respectively (see the charge, $S_z$, $M_{zu}$, and $M_{zv}$ currents in the SM~\cite{SuMa}). 
The intensity of the multipole currents can be of the same order of magnitude of the charge currents, with a much 
richer dependence on \(\mathbf{n}\). To analyze this dependence, we write the general functional form 
of \(J_{\alpha}^{O_{}}(\mathbf{n})=\sum_{p,q} \lambda^{O_{}}_{{\alpha};pq} n^p_xn^q_y\), where $p$ and $q$ are nonnegative integers and
$\mathbf n=(\cos\theta,\sin\theta)$, with $\theta$ measured from the $x$ axis.For multipole components $O_a$ transforming according to an irrep $\Gamma$, the symmetry constraint is 
\begin{equation}
J_i^{O_a}(R_g\mathbf n)=\sum_{j,b}R_{g,ij}D^{\Gamma}_{ab}(g)J_j^{O_b}(\mathbf n). 
\label{e1}
\end{equation}
%
Here, $R_g$ acts on the current and polarization directions, while $D^\Gamma(g)$ acts on the multipole components within the irrep $\Gamma$.
For the leading linear dependence in $\mathbf n$, the response is constrained by $E\otimes E\otimes\Gamma$, where $E$ is the irrep of the in-plane current $(J_x,J_y)$ and $\mathbf{n}$, and $\Gamma$ is the irrep of the 
transported multipole. For one-dimensional multipoles, $\Gamma=A_{1},A_{2},B_{1},B_{2}$, the decomposition  $E\otimes E=A_{1}\oplus A_{2}\oplus B_{1}\oplus B_{2}$ directly selects the corresponding response tensor, giving $(J_x,J_y)\propto(n_x,n_y)$, $(n_y,-n_x)$, $(n_x,-n_y)$, and $(n_y,n_x)$ for $A_{1}$, $A_{2}$, $B_{1}$, and $B_{2}$ linear dependence, respectively (see SM Sec. S3~\cite{SuMa}).
\begin{table}[t]
\centering
\caption{Classification of charge, spin, EQ, and MO channels for the SPG \(^{-1}4{}^{1}m{}^{-1}m\).}
\label{tab:spg_multipoles_compact}
\begin{tabular}{c|ccccc|l}
\hline\hline
Irrep
& \({}^{1}E\)
& \(2{}^{-1}C_{4z}\)
& \({}^{1}C_{2z}\)
& \(2{}^{1}\sigma_v\)
& \(2{}^{-1}\sigma_d\)
& Channels \\
\hline
\(A_{1}\)
& 1 & 1 & 1 & 1 & 1
& Charge, \(Q_u\), \(M_{zv}\) \\
\hline
\(A_{2}\)
& 1 & 1 & 1 & \(-1\) & \(-1\)
& \(M_{zxy}\) \\
\hline
\(B_{1}\)
& 1 & \(-1\) & 1 & 1 & \(-1\)
& \(S_z\), \(Q_v\), \(M_{zu}\) \\
\hline
\(B_{2}\)
& 1 & \(-1\) & 1 & \(-1\) & 1
& \(Q_{xy}\) \\
\hline
\multirow{2}{*}{\(E\)}
& \multirow{2}{*}{2}
& \multirow{2}{*}{0}
& \multirow{2}{*}{\(-2\)}
& \multirow{2}{*}{0}
& \multirow{2}{*}{0}
& \((Q_{xz}, Q_{yz})\) \\
& & & & & & \((M_{zxz}, M_{zyz})\) \\
\hline\hline
\end{tabular}
\end{table}

Charge, spin, EQs, and MOs in the LLM fall into five different categories depending on how they transform 
under group operations and their associated currents depend on $\mathbf{n}$ [Table~\ref{tab:spg_multipoles_compact}]. 
Following Eq.~(\ref{e1}), the multipole currents belonging to the four one-dimensional irreps are expressed as
\begin{equation}
J_x^{O}+iJ_y^{O}
=
\eta_\Gamma
\sum_{\substack{|m|\leq N\\
m\equiv s_\Gamma\;(\mathrm{mod}\,4)}}
c_m^{O} e^{im\theta}\:,
\label{eq:lieb_allowed_harmonics}
\end{equation}
where $s_\Gamma=1$ for $A$ irreps and $-1$ for $B$ irreps, while $\eta_\Gamma=1$ for $A_{1},B_{1}$ and $i$ for $A_{2},B_{2}$. Here, $c_m^O\in\mathbb{R}$. $E$-type multipole currents are forbidden for LLM. The harmonic cutoff, $N$, specifies an angular expansion at fixed pulse parameters. Figures~\ref{fig:2}(c) through \ref{fig:2}(f) show that the $Q_u$, $Q_v$, $Q_{xy}$, and $M_{zxy}$ currents are accurately described by Eq.~(\ref{eq:lieb_allowed_harmonics}). The charge, $Q_u$, and $M_{zv}$ currents transform as $A_{1}$ and consequently follow the same symmetry constraints with similar angular dependence on \(\mathbf{n}\) with a 
dominant longitudinal response [Fig.~\ref{fig:2}(c)].  In contrast, the spin, $Q_v$, and $M_{zu}$ transform as $B_{1}$ 
irreps [Fig.~\ref{fig:2}(d)]. This can lead to a charge-based Hall-like current by $Q_v$ EQs, similar to the spin and $M_{zu}$ 
Hall effect, along the transverse direction to the pulse, when the pulse is along the $(x \pm y)$ direction [Fig.~\ref{fig:2}(d)]. 
The $Q_{xy}$ ($B_{2}$) and $M_{zxy}$ ($A_{2}$) currents exhibit stronger transverse responses compared to the 
longitudinal ones. A transverse $Q_{xy}$ current is symmetry-allowed when the pulse polarization lies along the $\pm x$ 
or $\pm y$ directions [Fig.~\ref{fig:2}(e)]. The $M_{zxy}$ current exhibits a pronounced transverse response across the 
polarization-angle scan [Fig.~\ref{fig:2}(f)]. Its leading transverse current response is independent of the direction of 
the polarization, whereas higher symmetry-allowed harmonics can generate a longitudinal component at generic 
polarization angles. The calculated response, therefore, identifies $M_{zxy}$ as a promising channel for optically 
driven Hall-like transport. 

\begin{figure}
    \centering
    \includegraphics[width=0.99\linewidth]{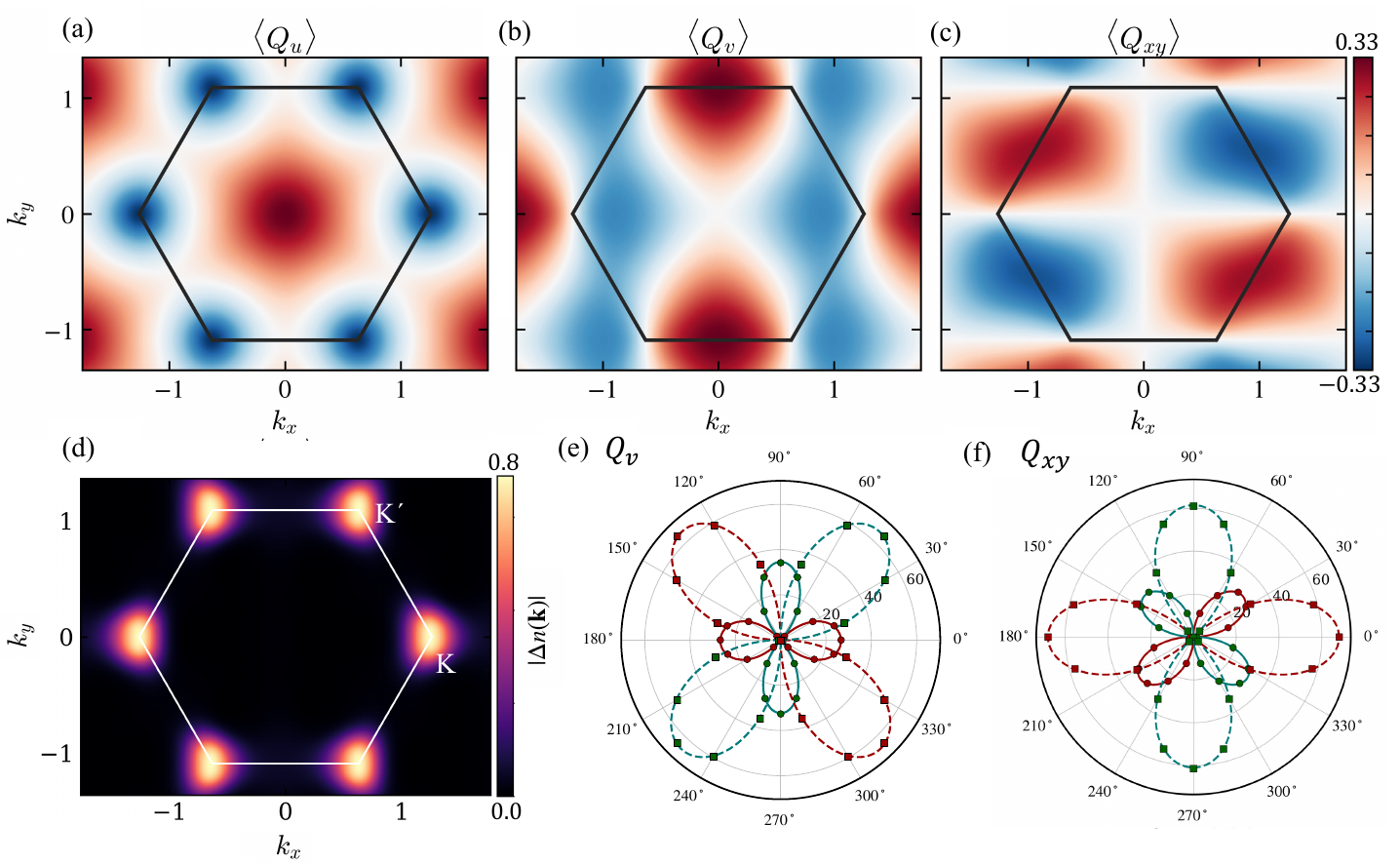}
    \caption{(a) $Q_{u}$, (b) $Q_{v}$, and (c) $Q_{xy}$ EQ textures for the valence band for TMD model 
    in the full hexagonal Brillouin zone. (d) The excitation spectrum under the valley-gap tuned linearly 
    polarized single-cycle pulse along the $x$-direction.  Longitudinal (solid) and transverse (dashed) currents 
    for (e) EQ $Q_{v}$ [\(J_{\parallel}^{Q_v}\) and \(J_{\perp}^{Q_v}\)] and (f) $Q_{xy}$ [\(J_{\parallel}^{Q_{xy}}\) 
    and \(J_{\perp}^{Q_{xy}}\)] currents relative to the pulse polarization. The red and green curves denote 
    the positive and negative values, respectively. Dots and squares are numerical results, while solid and 
    dashed curves are symmetry fits.}
    \label{fig:3}
\end{figure}

\textit{EQ currents in 2D TMDs ---} Group-VI TMDs constitute a well-known class of 2D semiconductors 
with coupled spin-valley physics~\cite{xiao2012coupled, manzeli20172d, lee2012synthesis, van2013grains}. 
The time-reversal-conjugate valleys \(K\) and \(K^\prime\) of TMDs can be selectively excited by circularly 
polarized light~\cite{xiao2012coupled, cao2012valley, zeng2012valley}. Thus, TMDs have emerged as a 
versatile platform for exploring ultrafast spin, valley, and orbital 
phenomena~\cite{sharma2024direct, Kim2014,JimenezGalan2021,Koutensky2023,Motlagh2020,Motlagh2017}. 
The band-edge states are dominated by transition-metal \(d\) orbitals: the CB minimum is primarily \(\ket{d_{z^2}}\)-like, 
whereas the VB maximum is formed by the chiral orbital combination 
\(\frac{1}{\sqrt{2}} \left( |d_{x^2-y^2}\rangle+i\tau |d_{xy}\rangle \right),  \) where \(\tau=\pm1\) labels the \(K\) and 
\(K^\prime\) valleys~\cite{xiao2012coupled}. 
We use a spin-degenerate three-band tight-binding model of \textcolor{blue}{WSe$_2$} in the absence of SOC in the \{\(\ket{d_{z^2}}\), $|d_{xy}\rangle$, 
$|d_{x^2-y^2}\rangle$\} basis [\cite{liu2013three}, SM Sec. S2~\cite{SuMa}]. The retained orbital 
subspace supports $Q_u$, $Q_v$ , and $Q_{xy}$ EQs. The $Q_{xz}$ and $Q_{yz}$ multipole textures vanish 
throughout the Brillouin zone, due to the $\sigma_h$ symmetry. Under the \( D_{3h}\) group,  \(Q_u\) is invariant 
following $A_1^\prime$, while in-plane EQ (\(Q_v,Q_{xy}\)) form an $E^\prime$-type quadrupolar doublet. This 
leads to forming a global \(Q_u\) EQ density with ferroic texture [Fig.~\ref{fig:3}(a)]. Although the local \(Q_v\) 
and \(Q_{xy}\) moments are forbidden by \( C_{3z}\), the (\(Q_v\), \(Q_{xy}\)) form EQ textures in momentum space 
[Figs.~\ref{fig:3}(b) and ~\ref{fig:3}(c)]. The \(Q_v\) and \(Q_{xy}\) EQ densities are symmetry-forbidden exactly 
at the valley centers, owing to the \(C_{3h}\) little group of the \(K/K^\prime\) wave vectors, and emerge for 
momenta displaced from \(K/K^\prime\). 

Thereafter, we calculate the currents for single-cycle, valley-gap-tuned, linearly polarized pulses along 
different directions, with an FWHM of 1.8~fs. A linearly polarized pulse excites both \(K\) and \(K^\prime\) 
valleys, since it can be decomposed into equal-amplitude left- and right-circularly polarized components 
[Fig.~\ref{fig:3}(d)]. For $x$-polarized excitation, we obtain finite longitudinal $J_x$, $J_x^{L_z}$, $J_x^{Q_u}$, and $J_x^{Q_v}$ currents,
and a transverse $J_y^{Q_{xy}}$ current [see Figs.~\ref{fig:3}(e) and~\ref{fig:3}(f)]. Since $(Q_v,Q_{xy})$ 
form an $E^\prime$-type quadrupolar doublet, the corresponding currents $(\mathbf{J}^{Q_v},\mathbf{J}^{Q_{xy}})$ 
transform jointly under the symmetry operations (see SM Sec. S3~\cite{SuMa}). The $Q_v$ and $Q_{xy}$ 
currents exhibit pronounced transverse components [Figs.~\ref{fig:3}(e) and \ref{fig:3}(f)]. Furthermore, the 
absence of $C_{2z}$ symmetry allows a nonreciprocal dependence of $\mathbf{n}$, such that reversing the 
pulse-polarization direction, \(\mathbf {n} \rightarrow -\mathbf n\), does not, in general, produce a current 
with the same magnitude.  

\begin{figure}
    \centering
    \includegraphics[width=0.99\linewidth]{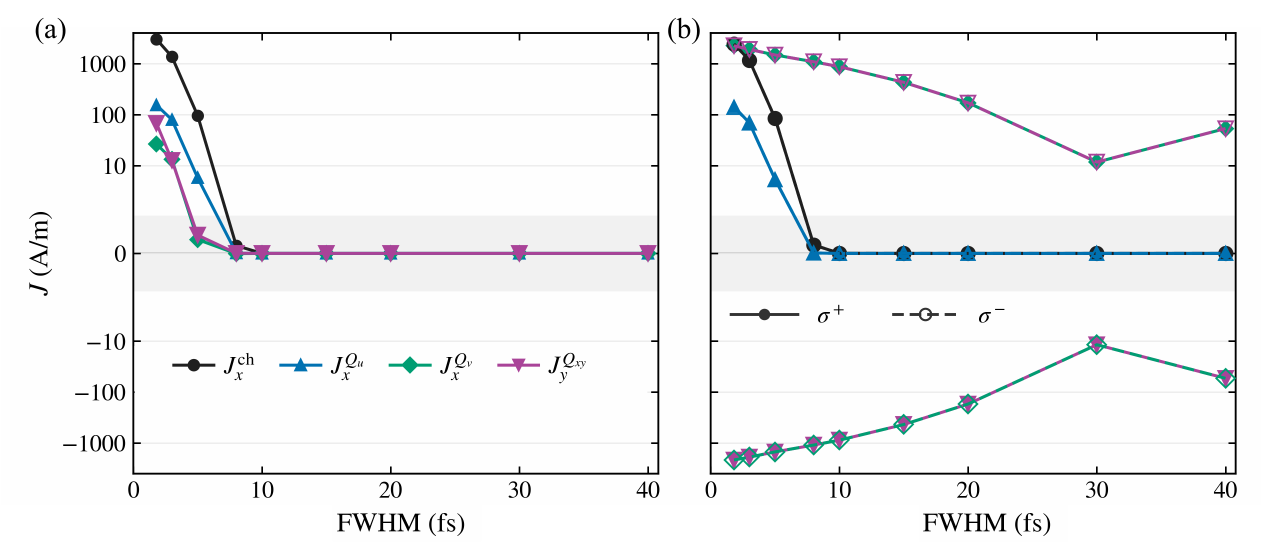}
    \caption{Residual charge, $Q_u$, $Q_v$, and $Q_{xy}$ currents for the TMD model as a function of 
    the pulse FWHM for (a) linear polarization along $x$ and (b) circular polarization. In (b), solid and dashed 
    lines denote $\sigma^+$ and $\sigma^-$ polarization, respectively. The photon energy and total fluence are 
    held fixed. The vertical axis uses a symmetric logarithmic scale with a linear region near zero.}
    \label{fig:4}
\end{figure}

\textit{Pulse-duration and polarization dependence ---}  Next, we examine the residual currents as the pulse 
duration increases at fixed total fluence. In the TMD model, linearly polarized few-cycle pulses produce intra-valley 
excitation asymmetries with approximately aligned dipole-like components around $K$ and $K^\prime$. This 
ferroic-like arrangement supports sizable residual charge and EQ currents [Fig.~\ref{fig:4}(a); SM Sec. S4.2 
\cite{SuMa}]. As the pulse duration increases, the asymmetric distributions become more concentrated near 
the valley centers and develop approximately opposite orientations. This antiferroic-like arrangement of 
the asymmetric excitations between the two valleys is consistent with a strong suppression of residual currents 
in the multicycle limit.

Circularly polarized few-cycle pulses excite one valley, where the asymmetric distribution generates finite 
charge and EQ currents. In the multicycle regime, the excitation approaches local $C_{3z}$ symmetry, 
while the charge and $Q_u$ currents are suppressed [Fig.~\ref{fig:4}(b); SM Sec. S4.2 \cite{SuMa}]. 
However, $C_{3z}$ does not require all EQ currents to vanish. For a $C_{3z}$-invariant residual density matrix,
the charge, $Q_u$, and $L_z$ currents vanish, while the combined current tensor of the $(Q_v,Q_{xy})$ $E'$ doublet admits nonzero components. Consistent with this symmetry constraint, the calculated $Q_v$ and $Q_{xy}$ currents remain finite over the investigated
multicycle range, while charge and orbital currents are suppressed, yielding a pure EQ response (SM Sec.~S5~\cite{SuMa}).
A multicycle pulse with right-handed circular polarization generates finite $J_{y}^{Q_{xy}}$ and $J_{x}^{Q_v}$ 
currents. Reversing the pulse helicity reverses their directions without changing the magnitude [Fig.~\ref{fig:4}(b)].

For the LLM, increasing the pulse FWHM strongly suppresses the residual charge, spin, and multipole currents 
under both linear and circular polarization [SM Sec. S4.1 \cite{SuMa}]. The suppression accompanies a 
nearly symmetric photoexcited distribution about the $X$ and $Y$ valleys, reducing the imbalance between 
states with opposite current contributions. Thus, although few-cycle pulses generate sizable multipole currents 
in both models, a circular excitation of the TMD supports residual EQ flow even when the charge current is 
strongly suppressed.

\textit{Summary and outlook ---} We have provided a microscopic theory of femtosecond-laser-induced EQ 
and MO currents in crystalline solids. These multipole currents have magnitudes comparable to conventional 
charge, spin, and orbital currents. In particular, our results demonstrate an ultrafast EQ Hall-like response, 
providing a charge-based analogue of Hall-like phenomena commonly associated with spin-dependent transport. 
Furthermore, we have shown pure EQ transport without charge and orbital transport in TMDs using the circularly 
polarized pulses in a multicycle regime. Their residual response is determined jointly by the photoexcited density matrix and the velocity--multipole matrix elements, without requiring equilibrium order in the transported multipole. Thus, both Lieb lattices and TMDs provide versatile platforms for observing EQ and MO transport. 

A possible route to experimentally detect the ultrafast MO currents is through the torque they exert on a suitably 
oriented altermagnetic detector~\cite{lxkx-ypbg, kang2025octupole}. Interfacial injection of the optically generated 
multipole currents could produce N\'eel-vector dynamics accessible through time-resolved magnetic 
probes~\cite{zhao2021large, jana2025x}. Recent predictions of ultrafast N\'eel-vector switching driven by 
spin-polarized charge currents further motivate exploring this possibility~\cite{harris2026ultrafast}. Furthermore, 
ultrafast EQ currents could produce an EQ accumulation at surfaces, which can be measured using polarization-resolved 
Kerr microscopy~\cite{lee2026observation}.

Finally, we note that higher-order multipole transport can emerge in $g$-wave and $i$-wave AMs with even richer 
dependence on the pulse polarization. ``\textit{Atomic altermagnets}'', with MO as leading-order, can provide a 
robust materials platform for MO-based transport ~\cite{jaeschke2025atomic}. Spin-orbit coupling can also induce 
sizable ultrafast MO currents in non-magnetic materials with heavy elements. At the same time, the electric analogue 
of altermagnetism is currently being explored~\cite{fang2026alterelectricity, jvv7-z2fq}, where an EQ density 
is the building block. Therefore, our results extend the paradigm of ultrafast optical transport beyond charge, spin, 
and orbital currents, revealing higher-rank multipole currents as a new class of optically driven quantum transport.

\textit{Acknowledgements.} SS acknowledges the funding through the Government of Ireland Postdoctoral Fellowship 
by Research Ireland under grant number GOIPD/2025/1092. Computational resources were provided by Trinity 
College Dublin Research IT.

\bibliography{ref_MO}

\end{document}